\documentclass{JFM-FLM_Au}

\usepackage{mathtools} 
\usepackage{booktabs}

\lefttitle{W. Jiang, D. T. Papageorgiou and Z. Ding}
\righttitle{Journal of Fluid Mechanics}

\title{Elasticity-driven mode selection in three-dimensional instabilities of falling viscoelastic films}

\author{Weiyang Jiang$^1$, Demetrios T. Papageorgiou$^2$ and Zijing Ding$^{1,3}$}

\affiliation{\aff{1}School of Energy Science and Engineering, Harbin Institute of Technology,
	Harbin, 150000,
	\aff{2}Department of Mathematics, Imperial College London, London SW7 2AZ, UK,
	\aff{3}International Research Center for Intelligent Fluid Mechanics, Harbin Institute of Technology,
	Harbin, 150000.
}

\corresau{Zijing Ding, \email{z.ding@hit.edu.cn}}

\begin{document}
\maketitle

\begin{abstract}
	We investigate the three-dimensional secondary instability of finite-amplitude travelling waves in a gravity-driven Oldroyd-B film. An eight-equation integral boundary-layer model is developed by retaining the film thickness, the streamwise and spanwise flow rates, and five depth-integrated polymeric stresses. The model reproduces the primary instability of the uniform film in the long-wave regime and is then used to compute periodic $\gamma_2$ travelling waves. Their stability is examined using Bloch--Floquet disturbances characterized by a spanwise wavenumber and a streamwise Floquet parameter. The results show that the stabilizing--destabilizing duality of elasticity found in two-dimensional primary instability persists in the three-dimensional secondary instability of finite-amplitude waves. Increasing the Weissenberg number can either promote or suppress disturbance growth, depending on the base-wave and spanwise scales, and can produce non-monotonic and re-entrant unstable regions. More importantly, elasticity and the spanwise wavenumber affect not only the growth-rate magnitude and unstable bandwidth but also the competition among synchronous, subharmonic and higher-period modes. Nonlinear simulations initialized with the dominant eigenfunctions connect this spectral reorganization to distinct aligned, staggered and higher-period surface patterns. The higher-period mode additionally exhibits a spanwise phase drift, producing an obliquely propagating three-dimensional structure in the laboratory frame. Thus, elasticity reorganizes the secondary-instability spectrum rather than simply amplifying or attenuating a fixed instability mechanism.
\end{abstract}


\section{Introduction}

Thin liquid films occur widely in biological, industrial and technological systems. Representative examples include the preocular tear film renewed during blinking \citep{Braun2007}, evaporating films in refrigeration and heat-exchange equipment \citep{Ribatski2005}, water films used for passive heat removal from nuclear-reactor containments \citep{Wang2016}, and photoresist layers deposited by spin coating in photolithographic fabrication \citep{Meyerhofer1978}, etc. Among these systems, gravity-driven liquid films provide a canonical example of an open interfacial flow in which gravity, inertia, viscosity and surface tension generate a hierarchy of instabilities and nonlinear wave states. These waves strongly influence interfacial transport and are therefore important in heat and mass transfer processes \citep{Oron1997a,Park2003,Kalliadasis2012}. The primary instability of a uniform film produces two-dimensional travelling waves, which may subsequently become unstable to disturbances varying in the spanwise direction. This secondary instability provides a route from two-dimensional wave trains to fully three-dimensional dynamics, including modulated wave fronts, irregular waves and localized solitary structures.

Experimental investigations have revealed several distinct routes from two- to three-dimensional film flow. \citet{Liu1995} identified synchronous and subharmonic transverse instabilities of forced two-dimensional waves, leading respectively to in-phase wave-front deformations and staggered herringbone-like patterns. For vertically falling water films, \citet{Park2003} observed the breakup of two-dimensional solitary waves into isolated horseshoe-shaped waves and clusters of dimples, together with a marked change in interfacial mass transfer. Three-dimensional solitary waves have also been generated and characterized at low Reynolds numbers \citep{Alekseenko2005}, while experiments combined with reduced-model computations have demonstrated the formation of localized coherent structures associated with surface turbulence \citep{Demekhin2010}. More recently, laser-induced fluorescence measurements by \citet{Kharlamov2015} showed that the two- to three-dimensional transition can cause strong transverse redistribution of liquid and the formation of rivulet-like regions with substantially different local flow rates. These observations establish that the transverse instability changes not only the free-surface geometry but also the internal transport and spatial distribution of the liquid.

Theoretical and computational studies have sought to identify the mechanisms selecting these three-dimensional states. Long-wave evolution equations were used by \citet{Joo1992b,Joo1992} to investigate three-dimensional instability and the development of irregular wave dynamics. \citet{Chang1994} demonstrated that secondary and tertiary instabilities can excite oblique waves, subharmonic checkerboard patterns and transverse phase modulations, while \citet{Cheng1995} described the competition between subharmonic and sideband secondary instabilities. Using a weighted-residual formulation, \citet{Scheid2006} reproduced several experimentally observed three-dimensional wave patterns and analysed their nonlinear development. Full Navier--Stokes simulations by \citet{Dietze2014} subsequently revealed complex vortical structures beneath three-dimensional surface waves that cannot be inferred from the interface shape alone. Because a periodic travelling wave admits disturbances with different phase shifts between neighbouring periods, its secondary stability can be classified using Bloch--Floquet theory. Applying this approach to fast, single-humped, quasi-solitary $\gamma_2$ waves, \citet{Kofman2014} identified competing instability modes associated with different portions of the wave. Collectively, these studies show that secondary instability involves not only the disturbance growth rate but also the selection of a spanwise wavelength and a Floquet mode.

The addition of viscoelasticity introduces a stress-relaxation time and makes the stability response more complex. Previous studies of planar viscoelastic falling films have concentrated primarily on the instability of a uniform layer and on two-dimensional nonlinear wave evolution \citep{Shaqfeh1989,Kang1995,Priyadarshi2023}. Even at this level, elasticity does not act as a monotonically stabilizing or destabilizing influence. \citet{Shaqfeh1989} showed that viscoelasticity can promote instability at small Reynolds numbers while suppressing disturbance growth at moderate Reynolds numbers, while more recent work has identified distinct free-surface and bulk elastic instability modes \citep{Priyadarshi2023}. \citet{Jiang2026} developed a four-equation integral boundary-layer model for a two-dimensional Oldroyd-B film that retains the flow rate and depth-integrated polymeric stresses as dynamical variables. That model captures both stabilizing and destabilizing effects of the Weissenberg number $Wi$ on the primary instability and predicts corresponding changes in the profiles and propagation speeds of nonlinear travelling waves. Thus, already in two dimensions, $Wi$ is not merely a parameter that uniformly increases or decreases a fixed growth rate.

Three-dimensional effects have been examined in related non-Newtonian free-surface problems, including oblique disturbances of generalized-Newtonian falling films \citep{Mogilevskiy2020} and the ribbing instability of viscoelastic roll-coating flows \citep{Zevallos2005}. These studies, however, do not address the transverse stability of a finite-amplitude travelling wave in a planar gravity-driven viscoelastic film. To our knowledge, the three-dimensional secondary instability of such waves, and in particular the elasticity-driven competition among different Floquet modes, has not previously been investigated. The stability of a uniform film cannot determine this behaviour because a three-dimensional disturbance interacts with both the spatially periodic base state and the polymeric stresses carried by that state. Two questions therefore arise. First, how do $Wi$ and the spanwise wavenumber $k_y$ alter the disturbance growth rate and the extent of the unstable region? Second, do they change the competition among synchronous, subharmonic and higher-period disturbances, thereby selecting different three-dimensional patterns?

In this study, we develop an eight-equation integral boundary-layer model for a three-dimensional Oldroyd-B film by retaining the two flow-rate components and five depth-integrated polymeric stresses. After validating the model against the primary instability of the uniform film, we combine periodic $\gamma_2$ travelling waves with Bloch--Floquet analysis to determine their secondary stability over a range of $Wi$, $k_y$ and Floquet parameters. Nonlinear simulations initialized with the corresponding eigenfunctions are then used to connect the dominant linear modes to the resulting surface patterns. We show that the stabilizing--destabilizing duality of elasticity found in the two-dimensional problem persists in three dimensions: increasing $Wi$ can either enhance or suppress the secondary instability, depending on the spanwise scale and the base wave. More importantly, $Wi$ and $k_y$ affect not only the growth-rate magnitude but also the identity of the dominant mode, producing transitions among synchronous, subharmonic and higher-period disturbances. Elasticity therefore reorganizes the secondary-instability spectrum rather than simply amplifying or attenuating a fixed instability mechanism.

\section{Three-dimensional integral boundary-layer formulation}

\begin{figure}
	\centering
	\includegraphics[width=10cm]{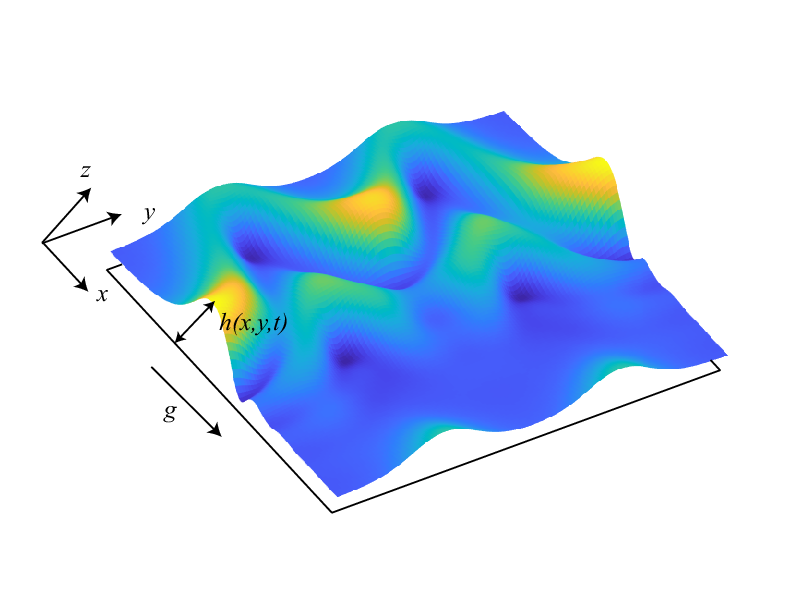}
	\caption{Schematic diagram of a three-dimensional viscoelastic fluid film flowing down a vertical planar substrate.}\label{fig01}
\end{figure}

We consider an incompressible viscoelastic film flowing down a vertical plane, as illustrated in figure~\ref{fig01}. The Cartesian coordinates $x$, $y$ and $z$ denote the streamwise, spanwise and wall-normal directions, respectively, and the free surface is located at $z=h(x,y,t)$. The velocity field is $\boldsymbol{u}=(u,v,w)^{\mathsf T}$ and the gravitational acceleration is $g$.

In this study the fluid is described by the incompressible Oldroyd-B model, and the governing equations and constitutive equation are decribed as

\begin{equation}
	\nabla\cdot \textbf{u}=0,
\end{equation}
\begin{equation}
	\rho(\frac{\partial \textbf{u}}{\partial t}+\textbf{u}\cdot\nabla\textbf{u})=-\nabla p+\rho\textbf{f}+\mu_s\boldsymbol{\nabla}^2\textbf{u}+\nabla\cdot\boldsymbol{\tau},
\end{equation}
\begin{equation}
	\boldsymbol{\tau}+\lambda(\frac{\boldsymbol{\partial\tau}}{\partial t}+\textbf{u}\cdot\nabla\boldsymbol{\tau}-\nabla \textbf{u}^T\cdot\boldsymbol{\tau}-\boldsymbol{\tau}\cdot\nabla \textbf{u})=\mu_p\left[\nabla \textbf{u}+(\nabla \textbf{u})^T\right].
\end{equation}
Here, $\nabla=(\partial_x+\partial_y+\partial_z)$ is vector differential operator, the body fore term is given by $\textbf{f}=(g,0,0)^T$, $\rho$ is the density, $\mu_s$ and $\mu_p$ are the solvent and polymer viscosities, respectively, $t$ is time, $\lambda$ is the polymer relaxation time, and $\boldsymbol{\tau}$ is ploymeric stress tensor.

At the wall $z=0$, both no-slip and no-penetration conditions are imposed:

\begin{equation}\label{boundary}
	u=v=w=0.
\end{equation}

At the free surface $z=h(x,y,t)$, the normal and tangential stress balances take the form

\begin{equation}
	-p+\boldsymbol{T}\cdot\boldsymbol{n}\cdot\boldsymbol{n}=\sigma\kappa,
\end{equation}
\begin{equation}
	\boldsymbol{T}\cdot\boldsymbol{n}\cdot\boldsymbol{t_1}=0, \qquad	\boldsymbol{T}\cdot\boldsymbol{n}\cdot\boldsymbol{t_2}=0,
\end{equation}
where $\boldsymbol{T}$ is the stress tensor, $\boldsymbol{n}=\frac{1}{\sqrt{1+h_x^2+h_y^2}}(-h_x\boldsymbol{e_x}-h_y\boldsymbol{e_y}+\boldsymbol{e_z})$, $\boldsymbol{t}_1=\frac{1}{\sqrt{1+h_x^2}}(\boldsymbol{e_x}+h_x\boldsymbol{e_z})$, and $\boldsymbol{t}_2=\frac{1}{\sqrt{1+h_y^2}}(\boldsymbol{e_y}+h_y\boldsymbol{e_z})$ are the unit normal and tangential vectors, respectively, $\sigma$ denotes surface tension. Moreover, $\kappa=-\boldsymbol{\nabla}\cdot\boldsymbol{n}$ denotes the curvature of the interface.

And finally, the system is closed by the kinematic condition:

\begin{equation}
	h_t+uh_x+vh_y-w=0.
\end{equation}

We nondimensionalize the governing equations using the mean film thickness $h_N$ and the Nusselt velocity $u_N=gh_N^2/(3\nu)$ as the characteristic length and velocity scales, respectively, where $\nu=(\mu_s+\mu_p)/\rho$ is the total kinematic viscosity. The polymeric stresses and pressure are scaled with $\mu_pu_N/h_N$ and $\rho\nu u_N/h_N$, respectively. According to long-wave theory, the film thickness is much smaller than the characteristic wavelength ($l$), we introduce the long-wave aspect ratio $\epsilon=h_N/l\ll1$, the relevant dimensionless parameters are

\begin{equation}
    Re=\frac{u_Nh_N}{\nu}, \qquad
    Wi=\frac{\lambda u_N}{h_N}, \qquad
    \beta=\frac{\mu_s}{\mu_s+\mu_p}, \qquad
    We=\frac{3\sigma}{\rho g h_N^2}.
\end{equation}
Here, $Re$ is the Reynolds number and measures the relative importance of inertia to viscous stresses. The Weissenberg number $Wi$ is the ratio of the polymer relaxation time $\lambda$ to the characteristic flow time $h_N/u_N$. The viscosity ratio $\beta$ gives the solvent contribution to the total viscosity, while $1-\beta$ gives the polymeric contribution. Finally, The Weber number $We$ denotes the dimensionless surface-tension parameter.

 We adopt the K\'{a}rm\'{a}n--Pohlhausen integral boundary layer approach, as applied to falling films by \citet{Shkadov1967}. Differently, we extend the self-similar polynomial closure from the velocity field to the polymeric stresses \citep{Jiang2026}, this additional stress closure allows the depth-integrated polymeric stresses to be retained as independent dynamical variables. We retain terms up to first order, $O(\epsilon)$, in the long-wave expansion of the governing and constitutive equations, while adopting the distinguished limit $\epsilon^2We=O(1)$ to retain capillary effects at leading order. Integrating the resulting equations across the film thickness and applying this closure yields an eight-equation three-dimensional integral boundary-layer (8IBL) model

\begingroup
\small
\begin{equation}
	\begin{aligned}\label{2.9}
			Re\left[
				q_{1,t}
				+\frac{6}{5}\left(\frac{q_1^2}{h}\right)_x
				+\frac{6}{5}\left(\frac{q_1q_2}{h}\right)_y
			\right]
			&=Weh(h_{xxx}+h_{xyy})+3h-\beta\frac{3q_1}{h^2}+(1-\beta)\left(-\frac{2B}{h}+A_x+C_y\right),
		\end{aligned}
\end{equation}
\begin{equation}
	\begin{aligned}
			Re\left[
				q_{2,t}
				+\frac{6}{5}\left(\frac{q_1q_2}{h}\right)_x
				+\frac{6}{5}\left(\frac{q_2^2}{h}\right)_y
			\right]
			&=Weh(h_{xxy}+h_{yyy})-\beta\frac{3q_2}{h^2} +(1-\beta)\left(-\frac{2E}{h}+C_x+D_y\right),
		\end{aligned}
\end{equation}
\begin{equation}
	\begin{aligned}
			A+Wi\Bigl[
				A_t+\frac{3A(q_{2y}-q_{1x}3A_xq_1+3A_yq_2-6Cq_{1y})}{5h}&+q_1\left(\frac{3Ah_x}{2h^2}-\frac{4B}{h^2}\right)+\frac{21Cq_1h_y}{10h^2}-\frac{3Ah_yq_2}{5h^2}\Bigr] \\&=2q_{1,x}-\frac{3q_1}{h}h_x,
		\end{aligned}
\end{equation}
\begin{equation}
	\begin{aligned}
			B+Wi\Bigl[
				B_t+\frac{3[B(q_{1,x}+2q_{2,y})+B_xq_1+q_2B_y-Eq_{1,y}]}{4h}+q_1\left(\frac{-3Bh_x+5Eh_y+9q_{1x}+9q_{2y}}{4h^2}\right) \\
			-\frac{15q_1(q_1h_x+q_2h_y)}{4h^3} -\frac{2Bh_yq_2}{h^2}\Bigr] =\frac{3q_1}{2h},
		\end{aligned}
\end{equation}
\begin{equation}
	\begin{aligned}
			C+Wi\Bigl[
				C_t+\frac{3(-Aq_{2,x}+C_xq_1+C_yq_2-Dq_{1,y})}{5h}&+\frac{(9Ch_x+21Dh_y-40E)q_1}{20h^2}+\frac{(9Ch_y-40B+21Ah_x)q_2}{20h^2}\Bigr]\\&=q_{1,y}+q_{2,x}-\frac{3(q_2h_x+q_1h_y)}{2h},
		\end{aligned}
\end{equation}
\begin{equation}
	\begin{aligned}
			D+Wi\Bigl[
				D_t+\frac{3D(q_{1,x}-q_{2,y})-6Cq_{2,x}+3q_1D_x+3q_2D_y}{5h}
			&+\frac{(21Ch_x+15Dh_y-40E)q_2}{10h^2}\\
			&-\frac{3Dh_xq_1}{5h^2}\Bigr]=2q_{2,y}-\frac{3q_2h_y}{h},
		\end{aligned}
\end{equation}
\begin{equation}
	\begin{aligned}
			E+Wi\Bigl[
				E_t+\frac{3E_xq_1+3q_2E_y+(6q_{1,x}+3q_{2,y})E-3Bq_{2,x}}{4h}&+q_2\left(\frac{5Bh_x-3Eh_y+9q_{1,x}+9q_{2,y}}{4h^2}\right) \\
			&-\frac{15q_2(h_xq_1+q_2h_y)}{4h^3}  -\frac{2Eq_1h_x}{h^2}\Bigr]=\frac{3q_2}{2h}.
		\end{aligned}
\end{equation}
\par
\endgroup

The reduced system is closed by the kinematic equation:

\begin{equation}\label{2.16}
	h_t+q_{1,x}+q_{2,y}=0,
\end{equation}
Equations~\eqref{2.9}--\eqref{2.16} constitute the final eight-equation three-dimensional IBL model for viscoelastic thin film flow. Its dependent variables are the film thickness $h$, the streamwise and spanwise flow rates $q_1$ and $q_2$, and the depth-integrated polymeric stresses $A$--$E$. The resulting closed system is When all spanwise quantities vanish, namely $q_2=C=D=E=0$, the system reduces to the four-equation two-dimensional IBL model reported by \cite{Jiang2026}. A detailed derivation of the three-dimensional model is provided in the \textcolor{blue}{supplementary material}.

\section{Linear Stability Analysis}
\subsection{Primary Instability}

For Newtonian parallel shear flows, Squire's transformation relates a three-dimensional normal mode to a two-dimensional mode at a Reynolds number no greater than that of the original disturbance. Consequently, the critical linear instability is governed by spanwise-uniform disturbances \citep{Squire1933}. \citet{Yih1955} extended Squire's theorem to isothermal free-surface flows, showing that the most dangerous disturbances are spanwise independent. Subsequent theoretical and experimental studies of falling films have likewise indicated that the primary instability of a flat film is dominated by two-dimensional disturbances. These disturbances first develop into nearly two-dimensional waves, which later acquire spanwise modulation through secondary instability and evolve into three-dimensional structures \citep{Park2003,Joo1992b,Kalliadasis2012}. This statement does not require every disturbance with $k_y\ne0$ to be stable or to have a smaller growth rate at identical transformed parameters; rather, it establishes the dominant role of two-dimensional disturbances at the onset of instability. For viscoelastic parallel flows, \citet{Furlan2022} demonstrated that Squire's theorem remains valid for both the upper-convected Maxwell (UCM) and Oldroyd--B models. Their direct applicability to the present free-surface film, however, is not assumed a priori because the deformable interface, capillary stresses and depth-integrated viscoelastic closure enter the stability problem explicitly. We therefore examine the three-dimensional primary stability of the uniform Nusselt film directly.

We introduce a normal mode perturbation to the uniform Nusselt state $\boldsymbol{X}_N$ in the form

\begin{equation}\label{eq:primary-normal-mode}
	\boldsymbol{X}(x,y,t)=\boldsymbol{X}_N
	+\delta\left[\hat{\boldsymbol{X}}\exp\left\{i(k_xx+k_yy)+\omega t\right\}+c.c.\right],
	\qquad \delta\ll1,
\end{equation}
where $c.c.$ denotes the complex conjugate, $k_x$ and $k_y$ are the streamwise and spanwise wavenumbers, respectively, and $\omega=\omega_r+i\omega_i$ are complex growth rate. Substitution of equation~\eqref{eq:primary-normal-mode} into the eight-equation IBL system \eqref{2.9}--\eqref{2.16} and retention of terms linear in $\delta$ yield an algebraic generalized eigenvalue problem for $\omega$. For validation, the same normal mode perturbation is applied to the full Navier--Stokes equations. The resulting eigenvalue problems are solved using Chebyshev collocation method . The componentwise linearized equations and boundary conditions are provided in the \textcolor{blue}{supplementary material.} 

\begin{figure}
	\centering
	\includegraphics[width=12cm]{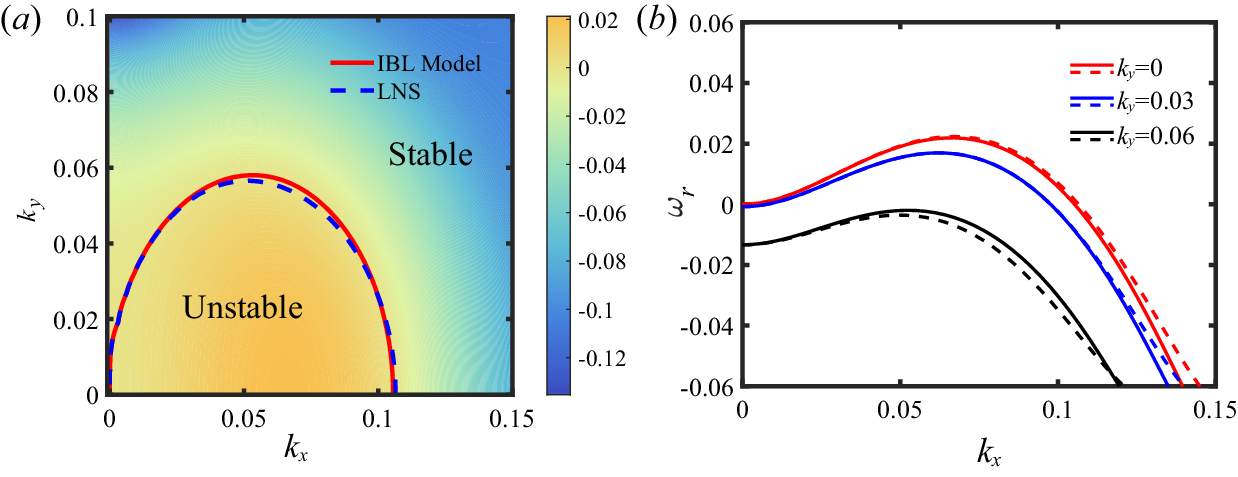}
	\caption{Primary instability of the uniform film. (a) Contours of the growth rate $\omega_r$ predicted by the IBL model in the $(k_x,k_y)$ plane; the colour bar corresponds to the IBL results. The red solid and blue dashed neutral curves ($\omega_r=0$) are obtained from the IBL model and the linearized Navier--Stokes equations, respectively. (b) Effective growth rate $\omega_r$ as a function of $k_x$ for different $k_y$ values. Solid and dashed curves represent the predictions of the IBL model and LNS, respectively. The parameters are fixed at $Wi=2$, $\beta=0.5$, $Re=10$ and $We=3000$.}\label{figPrimary}
\end{figure}

Figure~\ref{figPrimary} compares the primary-instability predictions of the IBL model with those obtained from the fully linearized Navier--Stokes (LNS) equations. The neutral curves in figure~\ref{figPrimary}(a) and the growth-rate curves in figure~\ref{figPrimary}(b) are in close agreement, supporting the accuracy of the reduced model for the primary linear dynamics. Purely spanwise disturbances, with $k_x=0$ and $k_y>0$, have negative growth rates and are therefore stable. For three-dimensional disturbances at a fixed streamwise wavenumber $k_x$, increasing $k_y$ consistently reduces the growth rate and progressively narrows the unstable range of $k_x$; when $k_y\gtrsim0.06$, the uniform film is stable over the entire range of $k_x$ considered. This trend is particularly clear in figure~\ref{figPrimary}(b): the two-dimensional disturbance ($k_y=0$) has the largest growth rate, the oblique disturbance with $k_y=0.03$ remains unstable but grows more slowly, and the disturbance with $k_y=0.06$ is stable for all $k_x$ shown. Consequently, when the initial disturbance components have comparable amplitudes, the two-dimensional streamwise mode is expected to dominate the early evolution and produce a finite-amplitude travelling wave before appreciable three-dimensional modulation develops. This observation motivates the following analysis of the secondary three-dimensional instability of such travelling waves.

\subsection{Travelling-wave base state and Bloch--Floquet formulation}

For the parameter regime considered here, the primary instability is dominated by streamwise disturbances, while spanwise disturbances are comparatively strongly damped. The flow therefore develops into a two-dimensional travelling wave propagating downstream at a constant speed $c$ \citep{Joo1992b,Park2003,Kalliadasis2012}. To obtain these two-dimensional travelling-wave solutions, we suppress all spanwise dependence by setting the derivatives with respect to $y$ and the associated variables $q_2$, $C$, $D$ and $E$ to zero. Under these assumptions, the three-dimensional eight-equation system reduces to the four-equation IBL model developed by \citet{Jiang2026}. To render the travelling wave stationary and facilitate comparisons of its evolution, we introduce the moving coordinate $\xi=x-ct$. The same coordinate system is also used in the subsequent nonlinear time-evolution analysis. A periodic travelling-wave solution can then be written as

\begin{equation}
	\begin{aligned}
		&\boldsymbol{X}_{tw}(\xi)=\bigl(h_0(\xi),q_{10}(\xi),0,A_0(\xi),B_0(\xi),0,0,0\bigr)^{\mathsf T},\qquad  \boldsymbol{X}_{tw}(\xi+L_x)=\boldsymbol{X}_{tw}(\xi).
	\end{aligned}
\end{equation}
Here, $L_x={2\pi}/{k_x}$ denotes one period wavelength of the travelling wave. The travelling-wave profiles and propagation speeds are computed using the two-dimensional model of \citet{Jiang2026}. In the moving frame, each travelling wave provides a finite-amplitude, spatially periodic base state for the secondary-instability analysis.

\begin{figure}
	\centering
	\includegraphics[width=12cm]{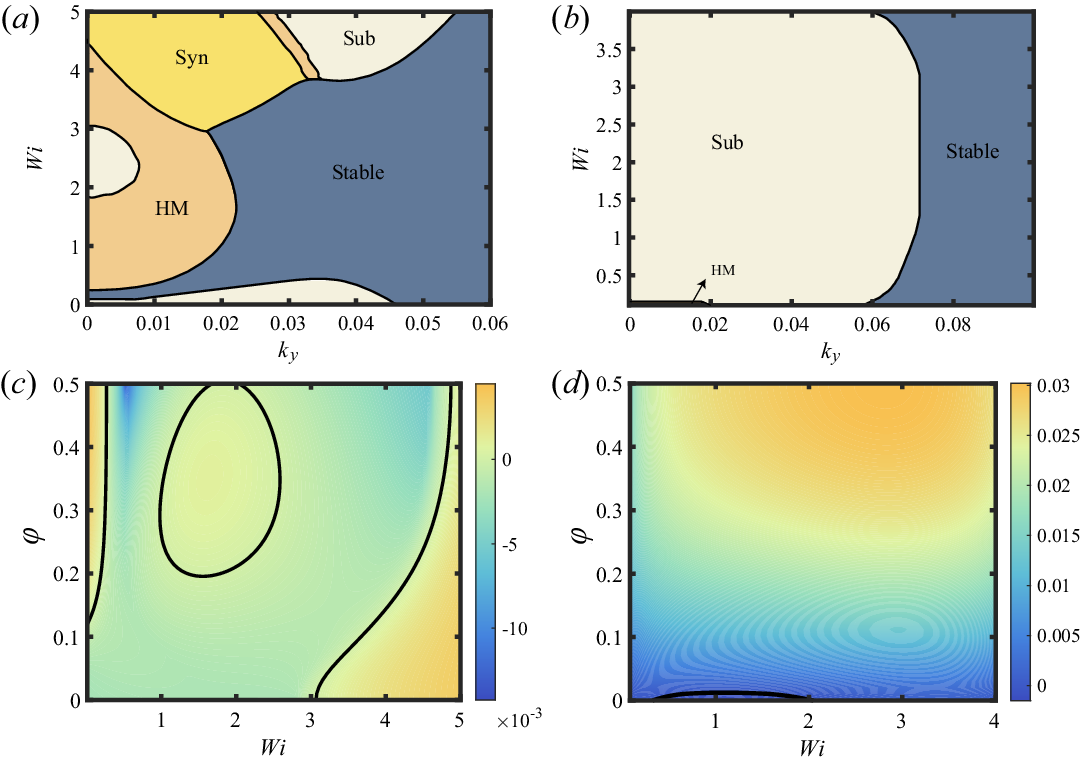}
	\caption{Secondary-stability characteristics of the travelling waves. (a,b) Stability diagrams in the $Wi$--$k_y$ plane for (a) $k_x=0.05$ and (b) $k_x=0.1$. The unstable regions are classified by comparing the temporal growth rates of four representative commensurate modes: synchronous (Syn, $\varphi=0$), subharmonic (Sub, $\varphi=1/2$) and higher-period modes (HM, $\varphi=1/3$ or $1/4$). Regions labelled Stable have no positive growth rate among these four modes. (c,d) Full detuning spectra of the temporal growth rate $\omega_r$ in the $\varphi$--$Wi$ plane at $k_y=0.02$, corresponding to panels (a) and (b), respectively. Thus, (c) has $k_x=0.05$ and (d) has $k_x=0.1$. The solid curves denote the neutral condition $\omega_r=0$. The other parameters are fixed at $Re=10$, $\beta=0.5$ and $We=3000$.}\label{fig03}
\end{figure}

Since the travelling-wave base state is periodic in $\xi$, we analyse its three-dimensional stability using Bloch--Floquet modes \citep{Scheid2006,Kalliadasis2012,Kofman2014}. A perturbation of relative amplitude $\delta$, characterized by the streamwise detuning parameter $\varphi$ and spanwise wavenumber $k_y$, is written as

\begin{equation}\label{eq3.2}
	\boldsymbol{X}(\xi,y,t)=\boldsymbol{X}_{tw}(\xi)
	+\delta\left[\hat{\boldsymbol{X}}(\xi)
	\exp(i\varphi k_x\xi+ik_y y+\omega t)+c.c.\right],
	\qquad \delta\ll1,
\end{equation}
where $\boldsymbol{X}=(h,q_1,q_2,A,B,C,D,E)^{\mathsf T}$, and $\hat{\boldsymbol{X}}(\xi)$ is $L_x$-periodic. The quantity $\varphi k_x$ is the Floquet, or detuning, wavenumber in the streamwise direction; hence the detuning parameter $\varphi$ is its ratio to the fundamental wavenumber $k_x=2\pi/L_x$ of the travelling wave. Owing to conjugate symmetry, it is sufficient to consider $\varphi\in[0,1/2]$ and $k_y\in[0,\infty)$. The cases $\varphi=0$ and $\varphi=1/2$ correspond to synchronous and subharmonic disturbances, respectively, while rational intermediate values describe higher-period modes. In the linear stability analysis, the detuning spectrum is computed across the full interval $\varphi\in[0,1/2]$, as illustrated in figures~\ref{fig03}(c,d). For comparisons among representative commensurate pattern classes and for the subsequent nonlinear simulations, we additionally single out $\varphi=0$, $1/2$, $1/3$ and $1/4$. These disturbances repeat after one, two, three and four periods of the base wave, respectively, and represent the simplest synchronous, period-doubled and higher-period responses. Thus, the full detuning scan is used to resolve the spectral dependence on $\varphi$, whereas the four selected values are used to compare representative mode classes and their nonlinear patterns. Where the terms ``dominant'' and ``stable'' refer specifically to this representative comparison, they are defined relative to these four Floquet parameters. The complex eigenvalue is written as $\omega=\omega_r+i\omega_i$, where $\omega_r$ is the effective growth rate: the travelling wave is unstable for $\omega_r>0$, stable for $\omega_r<0$ and neutrally stable for $\omega_r=0$. The imaginary part $\omega_i$ determines the temporal frequency; in the moving frame, the corresponding phase speed along the Bloch wavevector is $c_p=-\omega_i/\sqrt{(\varphi k_x)^2+k_y^2}$. 

Substituting equation \eqref{eq3.2} into system \eqref{2.9}--\eqref{2.16} yields a linear eigenvalue problem, which can be written as 

\begin{equation}\label{5.10}
	\mathscr{A}X=\omega \mathscr{B}X,
\end{equation}
where $\mathscr{A}$ and $\mathscr{B}$ are linear operators. The complete eight componentwise linearized equations are provided in the \textcolor{blue}{supplementary material.} Equation~\eqref{5.10} is discretized in $\xi$ using a Fourier pseudo-spectral method and solved for the leading eigenvalues \citep{Kofman2014}.

It should be noted that our analysis is restricted to the $\gamma_2$ travelling-wave branch. This choice is motivated by the strongly nonlinear nature of these waves and their pronounced localized deformation, which makes their transverse stability particularly relevant to the formation of three-dimensional wave patterns. In addition, the coupling between elastic stresses and the strongly deformed $\gamma_2$ structures may introduce instability mechanisms that are absent or substantially modified in Newtonian films. Rather than revisiting the transverse stability of the weakly nonlinear $\gamma_1$ branch, we therefore focus on the secondary three-dimensional instability of nonlinear $\gamma_2$ travelling waves, using a Bloch–Floquet analysis to quantify the unstable modes and their dependence on the viscoelastic parameters.

Figure~\ref{fig03} shows how elasticity and the spanwise wavenumber affect the secondary-instability boundaries and the competition among the representative commensurate Floquet modes. For $k_x=0.05$ (figure~\ref{fig03}a), the stability landscape is divided into several disconnected modal regions. At very small $Wi$, a thin subharmonic band extends over a relatively broad range of $k_y$. As $Wi$ increases, much of this band is stabilized, while higher-period disturbances become dominant at small spanwise wavenumbers. The higher-period region occupies a substantial portion of the low- and intermediate-$Wi$ regime and contains a small embedded subharmonic pocket near $k_y=0$. At larger $Wi$, the dominant mode changes to synchronous at small $k_y$. A separate subharmonic region appears at larger $k_y$ for $Wi\gtrsim3.8$, with a narrow higher-period tongue separating it from the synchronous region. Elasticity therefore changes not only the unstable spanwise range but also the phase relationship between disturbances on successive periods of the base wave.

The disconnected regions in figure~\ref{fig03}(a) produce strongly non-monotonic stability sequences at fixed $k_y$. At $k_y\approx0.04$, for example, the subharmonic instability present at small $Wi$ is suppressed over a broad intermediate interval and reappears when $Wi$ is increased beyond approximately $4$. At the smaller value $k_y=0.02$, the sequence is more complex: increasing $Wi$ produces transitions from a low-$Wi$ subharmonic instability through stable and higher-period intervals, followed by a second stable interval and finally a synchronous instability. Stability over an intermediate range of elasticity therefore does not imply stability at either smaller or larger $Wi$.

For $k_x=0.1$ (figure~\ref{fig03}b), the modal organization is considerably simpler. The range of Weissenberg numbers is restricted to $0.08\leq Wi\leq4$ because of the dual influence of elasticity on the primary instability. For this relatively large streamwise wavenumber, the uniform film is primary-stable outside this interval, and hence no finite-amplitude travelling wave is generated to serve as the base state for the secondary-stability analysis. Within the accessible travelling-wave branch, subharmonic disturbances dominate almost the entire unstable region, with higher-period modes confined to a very small region near the lower-left corner and no synchronous-dominant region visible. The finite $Wi$ extent of the diagram therefore reflects the existence range of the underlying travelling wave rather than a secondary-stability boundary.

The full detuning spectra in figures~\ref{fig03}(c,d), evaluated at $k_y=0.02$, clarify the different modal organizations in panels (a,b) and illustrate the dual role of elasticity at two different levels. For $k_x=0.05$ (figure~\ref{fig03}c), the effect of $Wi$ on the secondary instability is highly non-monotonic. The neutral contours separate a low-$Wi$ branch concentrated near the subharmonic limit $\varphi=1/2$, an isolated higher-period island centred approximately at $Wi=1.7$ and $\varphi=0.35$, and a large-$Wi$ branch that first appears at the synchronous limit $\varphi=0$ near $Wi=3.1$ and broadens towards larger $\varphi$ as $Wi$ increases. The stable gaps between these branches show that increasing elasticity can successively suppress and reactivate the secondary instability while changing the selected Floquet mode. For $k_x=0.1$ (figure~\ref{fig03}d), the secondary instability is predominantly subharmonic throughout the accessible travelling-wave branch. In this case, the stabilizing effect of large $Wi$ occurs at the primary-instability level: the uniform film is unstable and generates a travelling wave only for $0.08\leq Wi\leq4$, whereas at larger $Wi$ it becomes primary-stable and no travelling-wave base state exists. Thus, elasticity reorganizes the secondary-instability spectrum for $k_x=0.05$, but stabilizes the uniform film at large $Wi$ for $k_x=0.1$.

\section{Nonlinear evolution}
To investigate the nonlinear development beyond the linear regime, we integrate the three-dimensional IBL system~\eqref{2.9}--\eqref{2.16} in the moving coordinate $\xi=x-ct$, in which the underlying two-dimensional travelling wave is stationary. The governing equations retain exactly the same form as the original system after applying the derivative transformations

\begin{equation}
	\left.\frac{\partial}{\partial t}\right|_{x}
	=\left.\frac{\partial}{\partial t}\right|_{\xi}
	-c\frac{\partial}{\partial\xi},
	\qquad
	\frac{\partial}{\partial x}=\frac{\partial}{\partial\xi}.
\end{equation}
Thus, every time derivative in system \eqref{2.9}--\eqref{2.16} is replaced by $\partial_t-c\partial_\xi$, every streamwise derivative by the corresponding $\xi$ derivative, and the spanwise coordinate remains unchanged. All nonlinear simulations reported below are performed using this transformed eight-field system under the reference frame of the traveling wave.

The periodic computational domain used for each nonlinear simulation is chosen to be commensurate with the selected secondary mode. In the streamwise direction, the domain contains two, three or four periods of the base travelling wave for disturbances with $\varphi=1/2$, $1/3$ or $1/4$, respectively; synchronous disturbances with $\varphi=0$ are compatible with any integer multiple of $L_x$. The spanwise domain is likewise chosen as an integer multiple of the disturbance wavelength $2\pi/k_y$. Each spatial period is discretized using between $64\times64$ and $128\times128$ Fourier collocation points. These mode-dependent domains accommodate the imposed modulation and its nonlinear interactions without introducing a periodicity incompatible with the corresponding Floquet mode.

Each nonlinear simulation is initialized by perturbing the basic travelling wave with the most unstable eigenfunction obtained from the preceding Bloch--Floquet analysis. The eigenfunction is normalized so that the maximum perturbation amplitude in the film thickness is $\hat{h}_{\max}=0.01$, enabling a direct assessment of the nonlinear fate of the linearly most dangerous mode. The initial condition is written as

\begin{equation}
	\boldsymbol{X}(\xi,y,0)=\boldsymbol{X}_{tw}(\xi)
	+\hat{\boldsymbol{X}}(\xi)\exp(i\varphi k_x\xi+ik_yy)+c.c.
\end{equation}

The nonlinear system is integrated using the Jacobian-free Newton--GMRES procedure described in the \textcolor{blue}{supplementary material}. After spatial discretization, the eight-field system contains $N=8N_xN_y$ unknowns. The Jacobian-free formulation evaluates Jacobian--vector products without explicitly assembling or factorizing the full $N\times N$ Jacobian, thereby substantially reducing the memory requirement.

\begin{table}
	\centering
	\renewcommand{\arraystretch}{1.15}
	\setlength{\tabcolsep}{9pt}
	\begin{tabular}{@{}cccl@{}}
		\toprule
		Set & $Wi$ & $k_y$ & Dominant mode \\
		\midrule
		1 & 2.00 & 0.040 & Stable \\
		2 & 0.02 & 0.025 & Subharmonic \\
		3 & 4.00 & 0.020 & Synchronous \\
		4 & 2.00 & 0.020 & Higher-period \\
		\bottomrule
	\end{tabular}
	\caption{Parameter sets used in the nonlinear simulations and the corresponding dominant secondary-instability modes. All other parameters are as in figure~\ref{fig03}(a).}
	\label{tab:simulation-parameters}
\end{table}



\begin{figure}
	\centering
	\includegraphics[width=\linewidth]{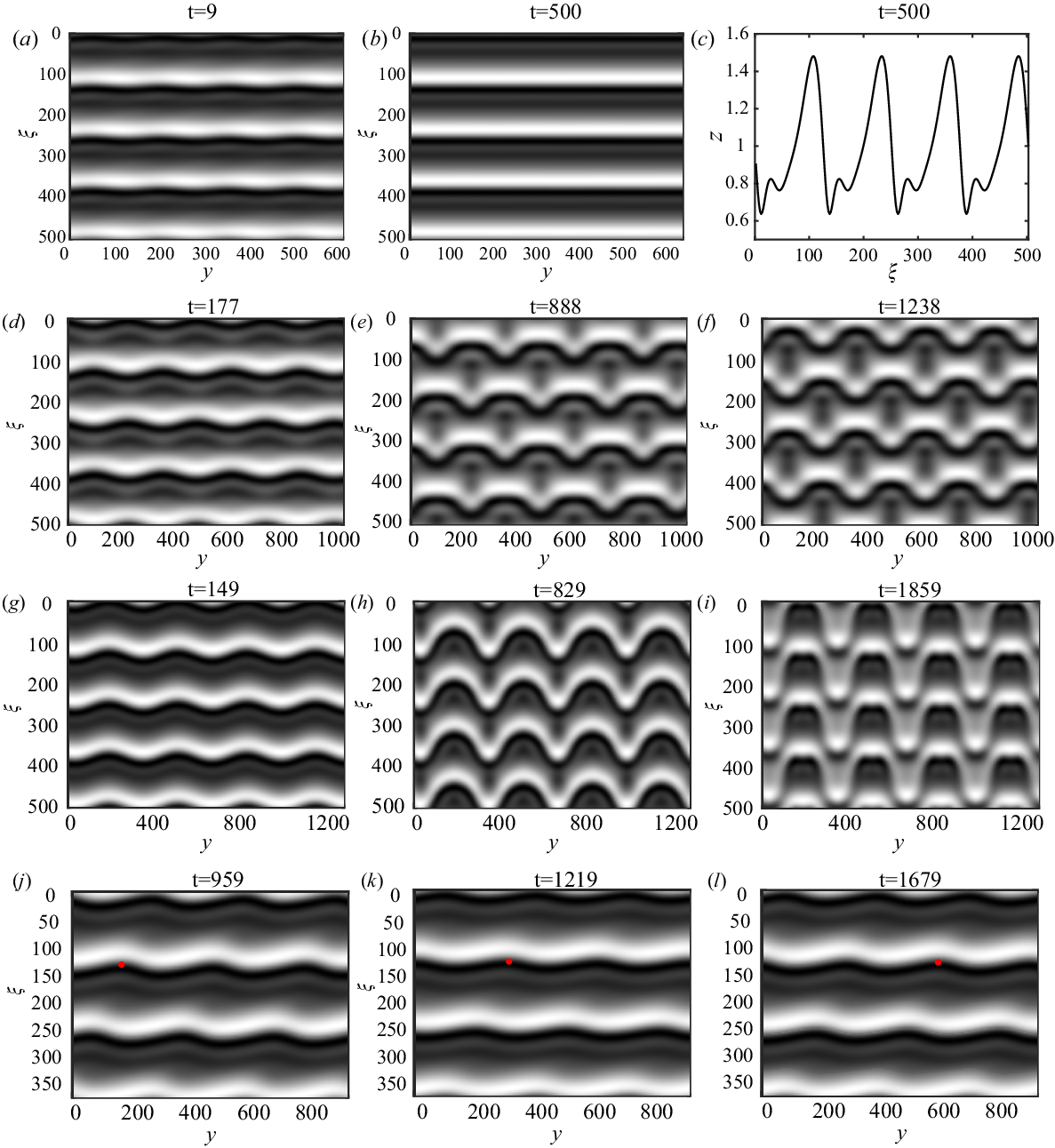}
	\caption{Nonlinear evolution of the free surface for the parameter sets listed in table~\ref{tab:simulation-parameters}. (a,b) Decay of the disturbance for the stable set 1 at $t=9$ and $500$, respectively; (c) streamwise profile of the recovered two-dimensional travelling wave at $t=500$. (d--f) Development of the subharmonic instability for set 2, (g--i) development of the synchronous instability for set 3 and (j--l) development of the higher-period instability for set 4. The times are indicated above the panels. Greyscale denotes the film thickness, and the red markers in (j--l) track the spanwise displacement of a fixed phase point.}\label{fig05}
\end{figure}

To examine the nonlinear evolution associated with different stability regimes, four representative parameter points are selected from figure~\ref{fig03}. Their values and corresponding dominant modes are listed in table~\ref{tab:simulation-parameters}. Figure~\ref{fig05}(a--c) confirms the prediction for the stable set 1. The weak spanwise modulation visible at $t=9$ decays, and by $t=500$ the surface has recovered the underlying two-dimensional travelling wave shown in figure~\ref{fig05}(c). For the subharmonic disturbance of set 2, figure~\ref{fig05}(d--f), neighbouring wave fronts deform in opposite phase. The initially smooth corrugations grow and sharpen into a regularly staggered, scalloped cellular pattern composed of arch-shaped lobes and narrow connecting regions.

For the synchronous disturbance of set 3, figure~\ref{fig05}(g--i), successive wave fronts deform in phase. The initially weak corrugations grow into aligned arch-shaped cells and eventually form pronounced streamwise columns. This in-phase alignment distinguishes the synchronous pattern from the staggered structure generated by the subharmonic mode.

The higher-period disturbance of set 4, figure~\ref{fig05}(j--l), produces a smoother modulation but displays a clear spanwise drift. The red marker moves towards increasing $y$ as the pattern evolves, indicating propagation of the disturbance phase rather than a non-zero mean spanwise flux. From the Bloch--Floquet form in equation~\eqref{eq3.2}, a disturbance with $\omega_i\neq0$ has the spanwise phase velocity $c_y=-{\omega_i}/{k_y}$. For set 4, the leading higher-period eigenvalue has $\omega_i\approx-0.03$, whereas the leading synchronous and subharmonic eigenvalues considered here have vanishing imaginary parts. The sign of $\omega_i$, together with $k_y>0$, predicts propagation towards increasing $y$, consistent with the displacement of the marker in figure~\ref{fig05}(j--l). By contrast, $\omega_i=0$ indicates a stationary instability relative to the underlying travelling wave: these disturbances grow without a corresponding phase drift in the moving frame. The transformation $\xi=x-ct$ removes the downstream translation of the base wave but does not, by itself, force the perturbation frequency to vanish.

The different frequency behaviour is also consistent with the symmetry of the Floquet problem. The synchronous and subharmonic parameters $\varphi=0$ and $1/2$ are the centre and boundary of the Floquet interval, respectively, where disturbances with opposite streamwise Floquet wavenumbers are equivalent modulo the fundamental wavenumber of the base state. Their dominant instabilities can therefore be stationary in the moving frame. An intermediate Floquet parameter, by contrast, introduces a progressive streamwise phase shift between successive base-wave periods and permits a pair of oppositely travelling modes with non-zero frequencies. Its combination with the spanwise modulation produces the drifting three-dimensional structure observed here. If the modulation remains locked to the base wave in the streamwise direction, its velocity in the laboratory frame is approximately $(c,c_y)$. The resulting state may consequently be regarded as an obliquely drifting three-dimensional travelling wave, with propagation angle $\tan^{-1}(c_y/c)$ relative to the streamwise direction. Reflection symmetry in $y$ admits an equivalent state drifting in the opposite spanwise direction; the eigenfunction used in the initial condition selects one member of this pair.

\section{Conclusion}
We have investigated the three-dimensional secondary instability of finite-amplitude travelling waves in a falling Oldroyd-B film. An eight-equation integral boundary-layer model was derived by retaining the streamwise and spanwise flow rates together with five depth-integrated polymeric stresses. Its predictions for the primary instability of the uniform film agree closely with those of the linearized Navier--Stokes equations in the long-wave regime. Bloch--Floquet analysis was then used to determine the stability of periodic $\gamma_2$ travelling waves to synchronous, subharmonic and higher-period disturbances.

The results show that elasticity cannot be characterized as a uniformly stabilizing or destabilizing influence on the established waves. Instead, varying $Wi$ reorganizes the secondary-instability spectrum and changes both the unstable spanwise-wavenumber range and the dominant Floquet mode. For the longer base wave with $k_x=0.05$, the dominant instability changes from predominantly subharmonic disturbances at small $Wi$, through higher-period modes at intermediate $Wi$, to synchronous disturbances at small $k_y$ for larger $Wi$. At larger $k_y$, the suppression of the small-$Wi$ subharmonic instability is followed by its reappearance at sufficiently large $Wi$, giving a re-entrant unstable region. For $k_x=0.1$, the travelling-wave base state exists only over the restricted interval $0.08\leq Wi\leq4$, within which the secondary instability remains predominantly subharmonic. The response to elasticity therefore depends on both the scale of the base wave and that of the three-dimensional disturbance.

The nonlinear simulations connect this spectral reorganization to the resulting free-surface patterns. Disturbances seeded with the dominant eigenfunctions develop distinct synchronous, subharmonic and higher-period structures, whereas disturbances chosen from the stable region decay and recover the underlying two-dimensional travelling wave. The higher-period mode additionally displays a pronounced spanwise phase drift. When viewed in the laboratory frame, its downstream translation with the base wave and its transverse phase velocity combine to form an obliquely drifting three-dimensional travelling pattern. Overall, elasticity provides a means of controlling not only whether a finite-amplitude falling-film wave is transversely unstable, but also the spatial periodicity, spanwise scale and propagation character of the pattern selected beyond onset.
\bibliographystyle{jfm}
\bibliography{jfm}
\end{document}


\maketitle

\section{Derivation of the Eight-equation Three-Dimensional IBL Model}

The dimensionless governing and constitutive equations and their boundary conditions follow from the scales and long-wave ordering specified in \S 2 of the main text, following Jiang et al. (2026). For brevity, we do not reproduce their component forms here; instead, we proceed directly to the K\'{a}rm\'an--Pohlhausen integral-boundary-layer reduction. The leading-order solution is

\begin{equation}
	\begin{aligned}
		&u_0=\frac{3}{2}(2hz-z^2), \qquad \tau_{ij}=\left[
		\begin{array}{ccc}
			 2Wiu_z^2& 2Wiu_zv_z & u_z\\
			 2Wiu_zv_z     &2Wiv_z^2&v_z\\
			 u_z&v_z& 2w_z\\
		\end{array}\right]
	\end{aligned}
\end{equation}

Following the K\'{a}rm\'an--Pohlhausen approach, we assume that the velocity and stress profiles remain self-similar to their leading-order counterparts and write

\begin{equation}\label{3.2}
	\begin{aligned}
	u=\mathcal{U}(2hz-z^2),\quad v=\mathcal{V}(2hz-z^2) \quad \tau_{xx}=\mathcal{A}(h-z)^2,\\ \quad\tau_{xz}=\mathcal{B}(h-z) \quad	\tau_{xy}=\mathcal{C}(h-z)^2,\quad\tau_{yy}=\mathcal{D}(h-z)^2,\quad
	\tau_{yz}=\mathcal{E}(h-z).
	\end{aligned}
\end{equation}
The flow rates and depth-integrated stresses are then defined as

\begin{equation}
	q_1(x,y,t)=\int_{0}^{h}udz=\int_{0}^{h}\mathcal{U}(2hz-z^2)dz,
\end{equation}
\begin{equation}
	q_2(x,y,t)=\int_{0}^{h}vdz=\int_{0}^{h}\mathcal{V}(2hz-z^2)dz,
\end{equation}
\begin{equation}
	A(x,y,t)=\int_{0}^{h}\tau_{xx}dz=\int_0^{h}\mathcal{A}(h-z)^2dz,
\end{equation}
\begin{equation}
	B(x,y,t)=\int_{0}^{h}\tau_{xz}dz=\int_0^{h}\mathcal{B}(h-z)dz,
\end{equation}
\begin{equation}
	C(x,y,t)=\int_{0}^{h}\tau_{xy}dz=\int_0^{h}\mathcal{C}(h-z)^2dz,
\end{equation}
\begin{equation}
	D(x,y,t)=\int_{0}^{h}\tau_{yy}dz=\int_0^{h}\mathcal{D}(h-z)^2dz,
\end{equation}
\begin{equation}
	E(x,y,t)=\int_{0}^{h}\tau_{yz}dz=\int_0^{h}\mathcal{E}(h-z)dz,
\end{equation}

It follows that $\mathcal{U}=\frac{3q_1}{2h^3}$, $\mathcal{V}=\frac{3q_2}{2h^3}$, $\mathcal{A}=\frac{3A}{h^3}$, $\mathcal{B}=\frac{2B}{h^2}$, $\mathcal{C}=\frac{3C}{h^3}$, $\mathcal{D}=\frac{3D}{h^3}$, and $\mathcal{E}=\frac{2E}{h^2}$.

By integrating the momentum and constitutive equations across the film thickness, and applying the inverse coordinate transformation $(\partial_t,\partial_x)\rightarrow\epsilon^{-1}(\partial_t,\partial_x)$, we obtain

\begin{equation}\label{3.10}
	\begin{aligned}
		Re\int_0^{h}(u_{t}+uu_{x}+vu_y+wu_{z})dz=&-\int_0^{h} p_{x}dz+3h +\beta \int_0^{h} u_{zz}dz+(1-\beta)\int_0^{h}(\tau_{xx,x}+\tau_{xy,y}+\tau_{xz,z})dz,
	\end{aligned}
\end{equation}
\begin{equation}
	\begin{aligned}
		Re\int_0^{h}(v_{t}+uv_{x}+vv_y+wv_{z})dz=&-\int_0^{h} p_{y}dz +\beta \int_0^{h} v_{zz}dz+(1-\beta)\int_0^{h}(\tau_{xy,x}+\tau_{yy,y}+\tau_{yz,z})dz,
	\end{aligned}
\end{equation}
\begin{equation}
	\begin{aligned}
	\int_{0}^{h}\tau_{xx}dz+ Wi\int_{0}^{h}\left(\tau_{xx,t}+u\tau_{xx,x}+v\tau_{xx,y}+w\tau_{xx,z}-2 u_x\tau_{xx}-2u_y\tau_{xy}-2u_z\tau_{xz}\right)dz=\int_{0}^{h}2u_xdz
	\end{aligned}
\end{equation}
\begin{equation}
	\begin{aligned}
	\int_{0}^{h}\tau_{xy}dz+Wi\int_{0}^{h}(\tau_{xy,t}+ u\tau_{xy,x}+ v\tau_{xy,y}+ w\tau_{xy,z}+ w_z\tau_{xy}- v_x\tau_{xx}-v_z\tau_{xz} - u_y\tau_{yy} - u_z\tau_{yz})dz= \int_{0}^{h} u_y+ v_x dz,
	\end{aligned}
\end{equation}

\begin{equation}
	\begin{aligned}
		\int_{0}^{h}\tau_{xz}dz+ Wi\int_{0}^{h}(\tau_{xz,t}+u\tau_{xz,x}+ v\tau_{xz,y}+ w\tau_{xz,z}+\epsilon v_y\tau_{xz}-u_z\tau_{zz}-\epsilon u_y\tau_{yz})dz=\int_{0}^{h}u_zdz
	\end{aligned}
\end{equation}
\begin{equation}
	\int_{0}^{h}\tau_{yy}dz+Wi\int_{0}^{h}(\tau_{yy,t}+  u\tau_{yy,x} +  v\tau_{yy,y} + w\tau_{yy,z}-2 v_x\tau_{xy} - 2 v_y\tau_{yy} - 2v_z\tau_{yz} )dz=2\int_{0}^{h} v_y dz
\end{equation}
\begin{equation}\label{3.16}
	\begin{aligned}
		\int_{0}^{h}\tau_{yz}dz+Wi\int_{0}^{h}(\tau_{yz,t} -  v_x\tau_{xz} - v_y\tau_{yz} - w_z\tau_{yz} + u\tau_{yz,x} +  v\tau_{yz,y} +  w\tau_{yz,z} - v_z\tau_{zz})dz=\int_{0}^{h}v_z dz
	\end{aligned}
\end{equation}

Substituting the self-similar profiles into the depth-integrated equations and applying the wall, kinematic, and free-surface stress conditions yields the eight-equation IBL model system Eq. (2.9)--(2.16) presented in the main text.

\section{Fully Linearized Problem (Primary Instability)}
We decompose the parameters $X=(u,v,w,p,\tau_{xx},\tau_{xz},\tau_{xy},\tau_{yy},\tau_{yz},\tau_{zz},h)$ into a base state and a perturbed state:

\begin{equation}
	X=\bar{X}+\hat{X}\exp(ik_xx+ik_yy+\omega_t)
\end{equation}
where $\hat{X}$ is the amplitude of perturbation. After linearization, we obtain the following eigenvalue problem in $\omega$

\begin{equation}
	ik_x\hat{u}+ik_y\hat{v}+\mathbb{D}\hat{w}=0.
\end{equation}
\begin{equation}
	Re(\omega\hat{u}+ik_x\hat{u}\bar{u}+\hat{w}\mathbb{D}\bar{u})=-ik_x\hat{p}+\beta(\mathbb{D}^2-k_x^2-k_y^2)\hat{u}+(1-\beta)(ik_x\hat{\tau}_{xx}+ik_y\hat{\tau}_{xy}+\mathbb{D}\hat{\tau}_{xz}),
\end{equation}
\begin{equation}
	Re(\omega \hat{v}+ik_x\hat{v}\bar{u})=-ik_y\hat{p}+\beta(\mathbb{D}^2-k_x^2-k_y^2)\hat{v}+(1-\beta)(ik_x\hat{\tau}_{xy}+ik_y\hat{\tau}_{yy}+\mathbb{D}\hat{\tau}_{yz})
\end{equation}
\begin{equation}
	Re(\omega\hat{w}+ik_x\bar{u}\hat{w})=-\mathbb{D}\hat{p}+\beta(\mathbb{D}^2-k_x^2-k_y^2)\hat{w}+(1-\beta)(ik_x\hat{\tau}_{xz}+ik_y\hat{\tau}_{yz}+\mathbb{D}\hat{\tau}_{zz})
\end{equation}
\begin{equation}
	\hat{\tau}_{xx}+Wi\left[\omega\hat{\tau}_{xx}+ik_x\bar{u}\hat{\tau}_{xx}+\hat{w}\mathbb{D}\bar{\tau}_{xx}-2(ik_x\hat{u}\bar{\tau}_{xx}+\mathbb{D}\bar{u}\hat{\tau}_{xz}+\mathbb{D}\hat{u}\bar{\tau}_{xz})\right]=2ik_x\hat{u},
\end{equation}
\begin{equation}
	\hat{\tau}_{xz}+Wi\left(\omega\hat{\tau}_{xz}+ik_x\bar{u}\hat{\tau}_{xz}+\hat{w}\mathbb{D}\bar{\tau}_{xz}+ik_y\hat{v}\bar{\tau}_{xz}-\mathbb{D}\bar{u}\hat{\tau}_{zz}-ik_x\bar{\tau}_{xx}\hat{w}\right)=\mathbb{D}\hat{u}+ik_x\hat{w},
\end{equation}
\begin{equation}
	\hat{\tau}_{xy}+Wi(\omega\hat{\tau}_{xy}+ik_x\bar{u}\hat{\tau}_{xy}-ik_x\hat{v}\bar{\tau}_{xx}-\mathbb{D}\hat{v}\bar{\tau}_{xz}-\mathbb{D}\bar{u}\hat{\tau}_{yz})=ik_y\hat{u}+ik_x\hat{v},
\end{equation}
\begin{equation}
	\hat{\tau}_{yy}+Wi(\omega\hat{\tau}_{yy}+ik_x\bar{u}\hat{\tau}_{yy})=2ik_y\hat{v},
\end{equation}
\begin{equation}
	\hat{\tau}_{yz}+Wi(\omega\hat{\tau}_{yz}-ik_x\hat{v}\bar{\tau}_{xz}+ik_x\bar{u}\hat{\tau}_{yz})=\mathbb{D}\hat{v}+ik_y\hat{w}
\end{equation}
\begin{equation}
	\hat{\tau}_{zz}+Wi\left(\omega\hat{\tau}_{zz}+ik_x\bar{u}\hat{\tau}_{zz}-2ik_x\hat{w}\bar{\tau}_{xz}\right)=2\mathbb{D}\hat{w},
\end{equation}
\begin{equation}
	\omega\hat{h}+ik_x\bar{u}\hat{h}-\hat{w}=0,
\end{equation}
with the boundary conditions

\begin{equation}
	u|_{z=0}=v|_{z=0}=w|_{z=0}=0,
\end{equation}
\begin{equation}
	\beta(\mathbb{D}\hat{u}+ik_x\hat{w}-3
	\hat{h})+(1-\beta)(\hat{\tau}_{xz}-ik_x\hat{h}\bar{\tau}_{xx}-3\hat{h})=0,
\end{equation}
\begin{equation}
	\beta(\mathbb{D}\hat{v}+ik_y\hat{w})+(1-\beta)\hat{\tau}_{yz}=0,
\end{equation}
\begin{equation}
	-\hat{p}+3\cot\theta\hat{h}+\beta(-2ik_x\hat{h}\mathbb{D}\bar{u}+2\mathbb{D}\hat{w})+(1-\beta)(-2ik_x\hat{h}\bar{\tau}_{xz}+\hat{\tau}_{zz})=-(k_x^2+k_y^2)We\hat{h}.
\end{equation}
Here, $\mathbb{D}=\partial/\partial z$ is differential operator. The fully linearized problem is solved using a Chebyshev collocation method.
\section{Secondary Instability}
To study the secondary instability, we consider a periodic travelling-wave solution in the moving frame $\xi=x-ct$, where $L_x=2\pi/k_x$ is the base-wave period,
\begin{equation}
\boldsymbol{X}_{tw}(\xi)=\bigl(h_0(\xi),q_{10}(\xi),0,A_0(\xi),B_0(\xi),0,0,0\bigr)^{\mathsf T},\qquad \boldsymbol{X}_{tw}(\xi+L_x)=\boldsymbol{X}_{tw}(\xi),
\end{equation}
and we impose a small perturbation $\boldsymbol{X}'=(h',q_1',q_2',A',B',C',D',E')^{\mathsf T}$ on this base state. Since the base wave is periodic, we use the Bloch--Floquet representation
\begin{equation}
\begin{aligned}
\boldsymbol{X}(\xi,y,t)&=\boldsymbol{X}_{tw}(\xi)+\delta\left[\boldsymbol{X}'(\xi,y)e^{\omega t}+\mathrm{c.c.}\right],\\
\boldsymbol{X}'(\xi,y)&=\hat{\boldsymbol{X}}(\xi)\exp(i\varphi k_x\xi+ik_yy),\qquad \hat{\boldsymbol{X}}(\xi+L_x)=\hat{\boldsymbol{X}}(\xi),\qquad \delta\ll1.
\end{aligned}
\end{equation}
Here, $\varphi$ is the streamwise Floquet parameter, $k_y$ is the spanwise wavenumber, and $\hat{\boldsymbol{X}}$ is the periodic perturbation amplitude. Substituting this form into the IBL system and retaining terms linear in $\delta$ yields the following linearized equations.

\begin{equation}
	\omega h'-ch'_{\xi}+q_{1,\xi}'+q'_{2,y}=0,
\end{equation}
\begin{equation}
	\begin{aligned}
	Re\Bigl[\omega q'_{1}-cq'_{1,\xi}+\frac{12q_{10}q'_{1,\xi}+6q_{10}q'_{2,y}+12q'_{1}q_{10,\xi}}{5h_0}+\frac{12h_{0,\xi}q_{10}^2h'}{5h_0^3}-\frac{6(2q_{10}q'_{1}h_{0,\xi}+q_{10}^2h'_{\xi})+12q_{10}q_{10,\xi}h'}{5h_0^2}\Bigr]=\\
	We\left[h_0(h'_{\xi\xi\xi}+h'_{yy\xi})+h'h_{0,\xi\xi\xi}\right]+3h'-3\beta\left(\frac{q'_{1}}{h_0^2}-\frac{2q_{10}h'}{h_0^3}\right)	+(1-\beta)\left(\frac{-2B'_{1}}{h_0}+\frac{2B_0h'_1}{h_0^2}+A'_{1,\xi}+C'_{1,y}\right),
	\end{aligned}
\end{equation}
\begin{equation}
	\begin{aligned}
		Re\left[\omega q'_{2}-cq'_{2,\xi}+\frac{6}{5}\left(\frac{q_{10}q'_{2,\xi}+q_{10,\xi}q'_{2}}{h_0}-\frac{h_{0,\xi}q_{10}q'_{21}}{h_0^2}\right)\right]=Weh_0(h'_{\xi\xi y}+h'_{yyy})-3\beta\frac{q'_{2}}{h_0^2}
		\\+(1-\beta)\left(\frac{-2E'}{h_0}+C'_{\xi}+D'_{y}\right)
	\end{aligned}
\end{equation}
\begin{equation}
	\begin{aligned}
			A'+&Wi\Bigl[\omega A'-cA'_{\xi}+\frac{3A_0(q'_{2,y}-q'_{1,\xi})-3q_{10,\xi}A'+3A_{0,\xi}q'_{1}+3A'_{\xi}q_{10}}{5h_0}\\
			&-\frac{3A_{0,\xi}q_{10}h'-3A_0q_{10,\xi}h'}{5h_0^2}-\frac{3A_0q_{10}h_{0,\xi}h'}{h_0^3}+\frac{3[A_0q_{10}h'_{\xi}+(A_0q'_{11}+q_{10}A')h_{0,\xi}]}{2h_0^2}\\
			&-\frac{4q_{10}B'}{h_0^2}-4B_0\left(\frac{q'_{1}}{h_0^2}-\frac{2h'q_{10}}{h_0^3}\right)\Bigr]=2q'_{1,\xi}-\frac{3q_{10}h'_{\xi}}{h_0}-3\left(\frac{q'_{1}}{h_0}-\frac{q_{10}h'}{h_0^2}\right)h_{0,\xi}
	\end{aligned}
\end{equation}
\begin{equation}
	\begin{aligned}
			B'+&Wi\Bigl[
			\omega B'-cB'_{\xi}
			+\frac{3[B_{0}(q'_{1,\xi}+2q'_{2,y})+B_{0,\xi}q'_{1}+B'_{1,\xi}q_{10}]+3B'q_{10,\xi}}{4h_0}
			\\
			&\quad +\frac{-3B_{0,\xi}q_{10}h'+q_{10}(-3B_0h'_{\xi}-3B'h_{0,\xi}+9q'_{1,\xi}+9q'_{2,y})+9q'_{1}q_{10,\xi}}{4h_0^2}
			\\
			&\quad +\frac{-3B_0h_{0,\xi}q'_{1}-3B_0q_{10,\xi}h'}{4h_0^2}
			-\frac{15q_{10}^2h'_{\xi}+30q_{10}q'_{1}h_{0,\xi}}{4h_0^3}
			+\frac{45q_{10}^2h'h_{0,\xi}}{4h_0^4}
			\\
			&\quad +\frac{3B_0h_{0,\xi}q_{10}h'-9q_{10}q_{10,\xi}h'}{2h_0^3}\Bigr]=\frac{3}{2}\left(\frac{q'_{1}}{h_0}-\frac{q_{10}h'}{h_0^2}\right),
	\end{aligned}
\end{equation}
\begin{equation}
	\begin{aligned}
		C'+Wi\Bigl[\omega C'-cC'_{\xi}+\frac{3(-A_0 q'_{2,\xi}+C'_{\xi}q_{10})}{5h_0}+\frac{9h_{0,\xi}C'-40E'}{20h_0^2}q_{10}+\frac{-40B_0+21h_{0,\xi}A_0}{20h_0^2}q'_{2}\Bigr]\\
		\quad=q'_{1,y}+q'_{2,\xi}-\frac{3[q'_{2}h_{0,\xi}+h'_{y}q_{10}]}{2h_0},
	\end{aligned}
\end{equation}
\begin{equation}
	\begin{aligned}
		D'+Wi\left(\omega D'-cD'_{\xi}+\frac{3D'_{\xi}q_{10}+3D'q_{10,\xi}}{5h_0} - \frac{3D'h_{0,\xi}q_{10}}{5h_0^2}\right)=2 q'_{2,y}
	\end{aligned}
\end{equation}
\begin{equation}
	\begin{aligned}
			E'+Wi\Bigl[\omega E'-cE'_{\xi}+\frac{-3B_0q'_{2,\xi} + 3E'_{\xi}q_{10}+6q_{10,\xi}E'}{4h_0}
			+ \frac{5B_0h_{0,\xi}q'_{2} - 8q_{10}E'h_{0,\xi}+9q_{10,\xi}q'_{2}}{4h_0^2}\\
			\quad -\frac{15q'_{2}h_{0,\xi}q_{10}}{4h_0^3}\Bigr]=\frac{3q'_{2}}{2h_0}
	\end{aligned}
\end{equation}

The linearized equations can be recast in the generalized eigenvalue form
\begin{equation}\label{5.10}
	\mathscr{A}X=\omega \mathscr{B}X,
\end{equation}
where $\mathscr{A}$ and $\mathscr{B}$ are linear operators. 

\section{Jacobian-free Newton--GMRES method for nonlinear evolution}\label{appGMRES}
To compute the nonlinear evolution of the three-dimensional IBL system Eq(2.9)--(2.16), we collect the unknown variables into the state vector

\begin{equation}
	X=(h,q_1,q_2,A,B,C,D,E)^{\mathsf T},
\end{equation}
and rewrite the governing equations in the compact form

\begin{equation}
	X_t+\mathcal{N}(X)=0,
\end{equation}
where $\mathcal{N}(X)$ denotes the nonlinear spatial operator containing the advective contributions, the capillary terms and the viscoelastic source terms. In the nonlinear computations, periodic boundary conditions are imposed in both the streamwise and spanwise directions, and the spatial derivatives are evaluated by a Fourier pseudo-spectral method.

Time integration is performed by the Crank--Nicolson method. Given the numerical solution $X^n$ at time level $t^n$, the solution at the next time level $t^{n+1}=t^n+\Delta t$ is obtained from the nonlinear equation

\begin{equation}\label{GMRES-CN}
	\mathcal{F}(X^{n+1})=X^{n+1}-X^n+\frac{\Delta t}{2}\left[\mathcal{N}(X^{n+1})+\mathcal{N}(X^n)\right]=0.
\end{equation}
Therefore, each time step requires the solution of a nonlinear algebraic system for $X^{n+1}$.

This nonlinear system is solved by Newton's method. Let $X^{(k)}$ denote the $k$th Newton iterate. The Newton correction $\delta X^{(k)}$ is obtained from

\begin{equation}\label{GMRES-Newton}
	\mathbf{J}(X^{(k)})\,\delta X^{(k)}=-\mathcal{F}(X^{(k)}),
\end{equation}

where $\mathbf{J}(X^{(k)})$ is the Jacobian of $\mathcal{F}$ evaluated at $X^{(k)}$. The solution is then updated according to

\begin{equation}
	X^{(k+1)}=X^{(k)}+\delta X^{(k)}.
\end{equation}

Each linearized system is solved by the generalized minimal residual method (GMRES). To avoid forming the Jacobian matrix explicitly, a Jacobian-free strategy is employed. For an arbitrary vector $v$, the Jacobian--vector product is approximated by

\begin{equation}\label{GMRES-Jv}
	\mathbf{J}(X)v\approx \frac{\mathcal{F}(X+\varepsilon v)-\mathcal{F}(X)}{\varepsilon},
\end{equation}
where $\varepsilon$ is a small parameter. In this way, GMRES only requires evaluations of the nonlinear residual and does not require explicit assembly of the Jacobian matrix.

This point is also important from the viewpoint of memory consumption. After spatial discretization, the system has $N=8N_xN_y$ unknowns, so a conventional implicit solver such as \texttt{ode15s} would in principle require a Jacobian matrix of size $N\times N$. For a $128\times 128$ grid, this already corresponds to $N=131072$, and storing a dense Jacobian together with the associated work arrays may require several hundred gigabytes of memory, even exceeding $512$~GiB in practice. By contrast, Jacobian-free GMRES only stores a small number of Krylov vectors, so the memory cost is much lower and remains manageable for the present computations.

Hence, the numerical procedure at each time step consists of three stages. First, the Crank--Nicolson discretization is used to construct the nonlinear residual~\eqref{GMRES-CN}. Second, Newton's method is applied to linearize the nonlinear system. Third, the resulting linear correction equation is solved by a Jacobian-free GMRES iteration through equation~\eqref{GMRES-Jv}. This Newton--GMRES framework provides an efficient and robust approach for computing the nonlinear evolution of the three-dimensional IBL model.